\documentclass[conference]{IEEEtran}
\usepackage[T1]{fontenc}
\usepackage{cite}
\usepackage{amsmath,amssymb,amsfonts}
\usepackage{graphicx}
\usepackage{textcomp}
\usepackage{xcolor}
\usepackage{url}
\usepackage[hidelinks]{hyperref}
\hypersetup{
  pdftitle={Sub-Sample Delay Estimation in THz-TDS: Noise, Reflections, and Thickness Sensitivity},
  pdfauthor={Hossein Ghani; Mohammad Hossein Koohi Ghamsari; Mehdi Ahmadi-Boroujeni},
  pdfsubject={Terahertz time-domain spectroscopy and delay estimation},
  pdfkeywords={THz-TDS, time delay estimation, cross-correlation, timing jitter, thickness}
}
\newcommand{\figurescale}{0.82} 
\newcommand{\PPeak}{70.33}
\newcommand{\RPeak}{36.55}
\newcommand{\PParabola}{45.23}
\newcommand{\RParabola}{23.85}
\newcommand{\PCorr}{7.07}
\newcommand{\RCorr}{3.56}
\newcommand{\PPhase}{15.84}
\newcommand{\RPhase}{8.15}
\newcommand{\EchoCorr}{22.370}
\newcommand{\EchoPhase}{54.366}
\newcommand{\RefCorrMin}{6.217}
\newcommand{\RefCorrMax}{7.620}
\newcommand{\BiasCorr}{0.082}

\newcommand{\SlabCorr}{4.601}
\newcommand{\DirectCorr}{2.129}

\def\BibTeX{{\rm B\kern-.05em{\sc i\kern-.025em b}\kern-.08em
		T\kern-.1667em\lower.7ex\hbox{E}\kern-.125emX}}
\begin{document}
	
	\title{Sub-Sample Delay Estimation in THz-TDS: Noise, Reflections, and Thickness Sensitivity}
	
	\author{\IEEEauthorblockN{Hossein Ghani}
		\IEEEauthorblockA{\textit{Department of Electrical Engineering}\\
			\textit{Sharif University of Technology}\\
			Tehran, Iran\\
			hossein.ghani@sharif.edu}
		\and
		\IEEEauthorblockN{Mohammad Hossein Koohi Ghamsari}
		\IEEEauthorblockA{\textit{Department of Electrical Engineering}\\
			\textit{Sharif University of Technology}\\
			Tehran, Iran\\
			mohammad.koohi@sharif.edu}
		\and
		\IEEEauthorblockN{Mehdi Ahmadi-Boroujeni}
		\IEEEauthorblockA{\textit{Department of Electrical Engineering}\\
			\textit{Sharif University of Technology}\\
			Tehran, Iran\\
			ahmadi@sharif.edu}
	}
	
	\maketitle
	\bstctlcite{refstyle}

	\begin{abstract}
		Reliable delay estimation in terahertz time-domain spectroscopy (THz-TDS) requires distinguishing sampling error from noise and waveform distortion. In this paper, we compare four methods: sample-peak detection and parabolic fitting, which locate and refine pulse maxima; interpolated cross-correlation, which matches waveforms; and weighted phase-slope fitting, which extracts delay from spectral phase. We use eight reference pulses measured experimentally in our laboratory at 50 fs sampling intervals. Known delays are imposed numerically, and independent additive noise, multiplicative amplitude fluctuations, and first-order pointwise timing jitter are added to both channels. Weak echoes and a lossless polymer-like slab model assess reflection effects and thickness sensitivity. With 2\% additive and multiplicative noise standard deviations and 5 fs timing jitter, cross-correlation achieves a 95th-percentile absolute delay error of \PCorr{} fs, versus \PPhase{} fs for phase-slope fitting. Its maximum thickness RMSE increases from \DirectCorr{} to \SlabCorr{} $\mu$m when internal reflections are included. These results can guide estimator selection and uncertainty assessment for noncontact thickness measurements.
	\end{abstract}


	\section{Introduction}
	
	Millimeter-wave and terahertz technologies offer broad bandwidths and short wavelengths, supporting diverse applications in imaging and wireless communications \cite{koohi2025confocal,guo2026minimalist}. Terahertz spectroscopy is another important application for material characterization, with time-domain techniques providing access to both amplitude and phase information \cite{leung2025tutorial}. Recent progress in integrated terahertz detectors \cite{herter2025} and high-speed fiber-coupled terahertz time-domain spectroscopy (THz-TDS) systems \cite{jiang2025} extends the hardware available for compact and rapid measurements. These developments motivate quantitative signal processing that preserves timing and phase information in measured waveforms.
	
	THz-TDS records the transient electric field and obtains spectral information from its amplitude and phase with applications in chemical identification and imaging through obscuring structures \cite{jiang2026}, as well as metasurface-enhanced molecular fingerprint sensing \cite{wang2025}. Environmental conditions are an important factor in THz-TDS systems. For example, humidity effects and local dehumidification for THz-TDS measurements are examined \cite{ghani2026}. Such environmental control addresses atmospheric propagation artifacts, whereas random measurement fluctuations and delay-estimation errors require additional consideration.
	
	Delay and waveform shape are particularly relevant to material metrology. Recent transmission spectroscopy retrieves optical constants and sample thickness with deep-subwavelength precision \cite{beermann2025}, and terahertz characterization has been applied to contactless thickness measurements of ceramics \cite{gao2025}. Time-domain fitting has been developed for thin layers within thick materials \cite{zhong2025}, and incomplete-waveform fitting addresses overlapping pulses in film-thickness measurements \cite{xia2025}. Transfer-matrix inversion \cite{rashidi2025} and neural-network extraction of complex conductivity \cite{beddoes2025} further illustrate that material information generally requires interpreting an entire waveform or spectrum. Also, a single measured delay is useful, but its physical meaning depends on the propagation model.
	
	The associated noise cannot always be represented by a stationary background alone. For instance, signal estimation and noise covariance for uncertainty extraction are investigated in \cite{denakpo2025}. Moreover, additive, multiplicative, and timing-dependent noise are described within a time-domain likelihood framework \cite{mohtashemi2021}. Furthermore, uncertainty analysis links measurement errors to retrieved optical constants \cite{withaya2008}. Cross-correlation has also been used with an envelope to correct phase errors in reflection-mode THz-TDS \cite{koalla2024}.

	Sub-sample estimation itself has an established signal-processing basis. Interpolation of digitized echo delays is analyzed in \cite{cespedes1995}, and cross-correlation peak models are examined \cite{zhang2006}. Experimental polymer-film measurements demonstrate that physically relevant transmission delays can be only tens of femtoseconds \cite{kolpatzeck2021}. These studies motivate a focused question: how do simple delay estimators respond to different noise components and weak overlapping reflections when the imposed delay is known?
	
	In this work, we compare four delay-estimation methods in THz-TDS using eight experimentally measured reference pulses. Controlled numerical delays, additive noise, multiplicative fluctuations, and timing jitter allow us to evaluate each method against a known delay. Interpolated cross-correlation provides the lowest tail errors under the tested noisy conditions, while phase-slope fitting is nearly unbiased for noise-free shifts but more sensitive to overlapping echoes. We further examine weak reflections and a polymer-like slab model to show how waveform distortion affects delay estimation and thickness retrieval. These results provide practical guidance for selecting delay estimators and assessing reflection-induced errors in noncontact thickness measurements.

	\section{Recorded Data and Benchmark Methods}
	\subsection{Reference templates and evaluation protocol}
	
	\begin{figure}[!t]
  \centering\includegraphics[width=\figurescale\columnwidth]{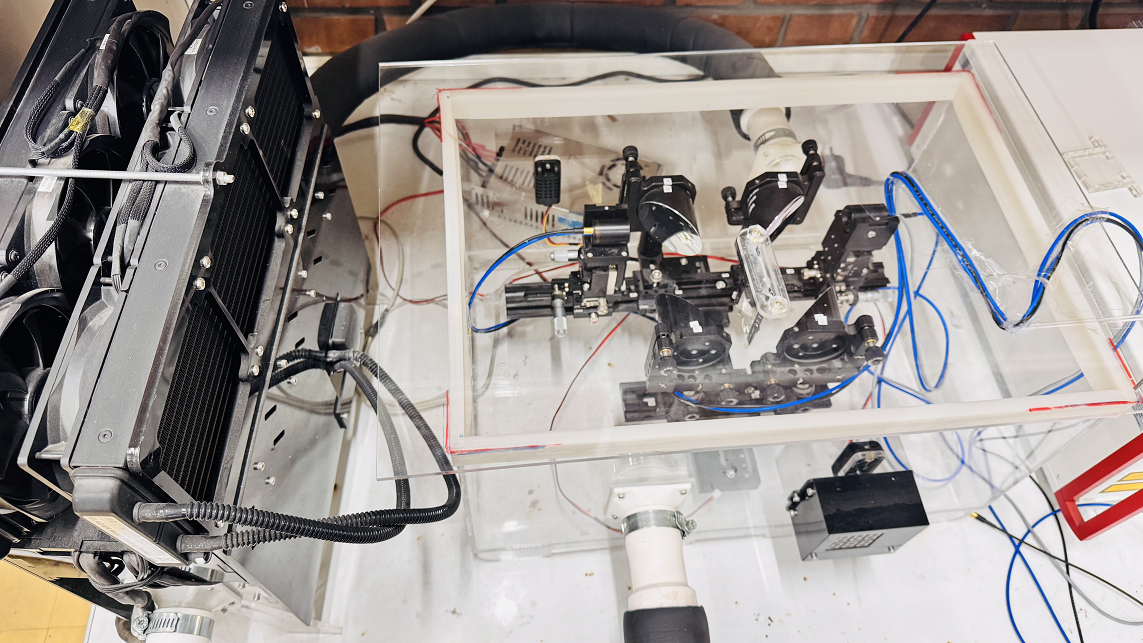}
  \caption{THz-TDS optical setup with the local dehumidification enclosure. Photograph reproduced from \cite{ghani2026}. The delay and thickness benchmarks in the present work are numerical.}
  \label{fig:setup}
\end{figure}

\begin{figure*}[!t]
		\centering\includegraphics[width=\figurescale\textwidth]{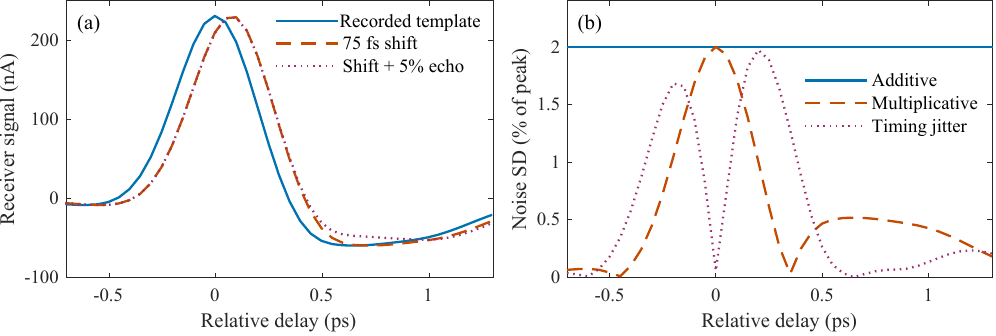}
		\caption{(a) Recorded, baseline-corrected, tapered pulse, its 75 fs shift, and the shifted pulse with a 5\% echo 0.60 ps later. (b) Noise SD at $s=0.02$: 2\% of peak, 2\% of local field, and 5 fs pointwise jitter.}
		\label{fig:model}
	\end{figure*}

Figure~\ref{fig:setup} shows the transmission-mode THz-TDS optical setup used to record the reference pulses, including the local dehumidification enclosure described in \cite{ghani2026}. The enclosure surrounds the optical core to reduce water-vapor-related propagation artifacts. The imposed delays, added noise, echoes, and slab-thickness scenarios in the present study are generated numerically from these recorded waveforms.
	
	The archive contains eight distinct reference traces, each with 1401 samples at $\Delta t=0.05$~ps. We exclude duplicate reference columns across 129 exports. IDs R01--R08 encode no order or conditions. We subtract the first eight samples' mean from the 80 samples around each positive peak and Hann-taper them. Both channels reuse the same recorded template and thus share its measurement noise. The reported errors measure sensitivity to added perturbations on these templates.
	
	We embed the templates in a 1024-point grid for fractional shifts by Fourier phase multiplication. The shared $[-2,5]$~ps gate, relative to the unperturbed pulse peak, captures the main pulse and early echoes. Figure~\ref{fig:model} shows the perturbations.

	\subsection{Noise and echo models}
	Let $u(t)$ denote a fixed template. The nominal signal pair is
	\begin{equation}\label{eq:signal}
		x_0(t)=u(t),\quad
		y_0(t)=g\{u(t-\tau)+a u(t-\tau-\delta)\},
	\end{equation}
	where $\tau$ is the target delay, $g$ a positive gain, and $a$ and $\delta$ the relative echo amplitude and separation. Both channels receive independent, zero-mean Gaussian perturbations. For either clean waveform $z(t)$, the noise variance is
	\begin{equation}\label{eq:noise}
		\sigma_z^2(t)=(sA_z)^2+[s z(t)]^2+
		[\sigma_t\dot z(t)]^2,
	\end{equation}
	Here, $A_z=\max_t|z(t)|$, $s$ is dimensionless, and $\dot z(t)=dz(t)/dt$. We set $\sigma_t=0.25s$~ps to span nonzero jitter levels of 1.25--25~fs (5~fs at $s=0.02$) without device calibration. Following \cite{mohtashemi2021}, we test additive, multiplicative, and first-order pointwise jitter terms separately and jointly with independent draws across time. The model excludes device-specific covariance, correlated drift, and whole-trace jitter, which is inseparable from $\tau$ without a timing reference.
	
	The noise sweep uses $s=0$, 0.005, 0.01, 0.02, 0.05, and 0.10, uniform delays in $[-265,265]$~fs, and $g\in[0.85,1.15]$. The noise standard deviations in~\eqref{eq:noise} scale with amplitude, so $g$ tests scale invariance at fixed SNR. Each setting uses 200 trials per reference (1600 pairs). The echo map uses $s=0.02$ (combined), $g=1$, amplitudes from $-0.10$ to $0.10$, separations from 0.10 to 2.0~ps, and 40 trials per reference per point. We use a fixed seed and matched draws across settings. The noise, echo, and slab experiments total 140800 synthetic pairs.

	\begin{figure*}[!t]
		\centering\includegraphics[width=\figurescale\textwidth]{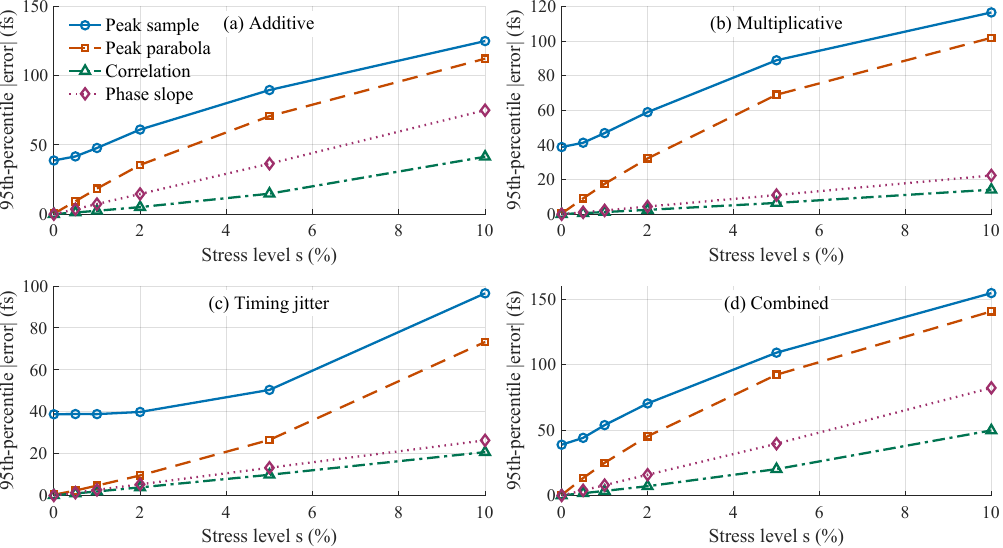}
		\caption{$Q_{95}$ versus stress for (a) additive noise, (b) multiplicative noise, (c) first-order pointwise jitter, and (d) their combination. Each point pools 200 trials per reference across eight references. Stress sets noise via Eq.~(\ref{eq:noise}), with no added noise at $s=0$.}
		\label{fig:noise}
	\end{figure*}

	\subsection{Four delay estimators and error measures}
	Each estimator receives the gated noisy reference $x(t)$ and comparison $y(t)$ at $\Delta t=50$ fs. Positive delay means that $y(t)$ arrives later than $x(t)$.
	
	\textit{1) Sample-peak detection:} For maximum positive samples at indices $k_x$ and $k_y$, the delay is $\hat\tau=(k_y-k_x)\Delta t$. Noise may shift either detected maximum.
	
	\textit{2) Parabolic peak fitting:} For a waveform $v$, fit a parabola to its peak $v_k$ and its immediate neighbors $v_{k-1}$ and $v_{k+1}$. The fractional sample offset is
	\begin{equation}\label{eq:peakoffset}
		q=\frac{v_{k-1}-v_{k+1}}
		{2(v_{k-1}-2v_k+v_{k+1})}.
	\end{equation}
	The delay is $\hat\tau=[(k_y+q_y)-(k_x+q_x)]\Delta t$. Without an interior, concave peak, the uncorrected sample position is used.
	
	\textit{3) Interpolated cross-correlation:} The linear cross-correlation is $r_{yx}[\ell]=\sum_k y[k]x[k-\ell]$, with integer lag $\ell$ and zero-valued samples outside the gate. Its peak lag $\ell_{\max}$ within $|\ell\Delta t|\leq3$ ps is refined by Eq.~(\ref{eq:peakoffset}), giving $\hat\tau=(\ell_{\max}+q_c)\Delta t$, where $q_c$ is the fractional correction.
	
	\textit{4) Weighted phase-slope fitting:} Let $X(f)$ and $Y(f)$ be the 1024-point zero-padded Fourier transforms of the gated signals. We fit the unwrapped phase $\phi(f)=\arg[Y(f)X^*(f)]$ to $\alpha+bf$ over 0.35--1.50~THz, which contains 77\% of the reference spectral energy. Weighted least squares uses weights $|X(f)|^2$; the fitted slope $b$ gives
	\begin{equation}\label{eq:phasedelay}
		\hat\tau=-\frac{b}{2\pi}.
	\end{equation}
	With phase in radians and frequency in THz, this expression gives delay in ps. All four estimators receive only the perturbed signal pair; the imposed delay and an unperturbed reference are unavailable to them.
	
	\textit{Error measures:} For trial $i$, the signed error is $e_i=\hat\tau_i-\tau_i$. Across $N$ trials, we report $\mathrm{RMSE}=\sqrt{\frac{1}{N}\sum_{i=1}^{N}e_i^2}$ and the empirical 95th percentile $Q_{95}(|e|)$ at rank $\lceil0.95N\rceil$ of sorted $|e_i|$, both in fs.
	
	A separate sweep over $[-25,25]$ fs examines interpolation bias across one 50 fs interval with no added noise. Fixed recorded noise is present. Trial counts are equal across references, and per-reference results are also inspected.

	\begin{figure*}[!t]
		\centering\includegraphics[width=\figurescale\textwidth]{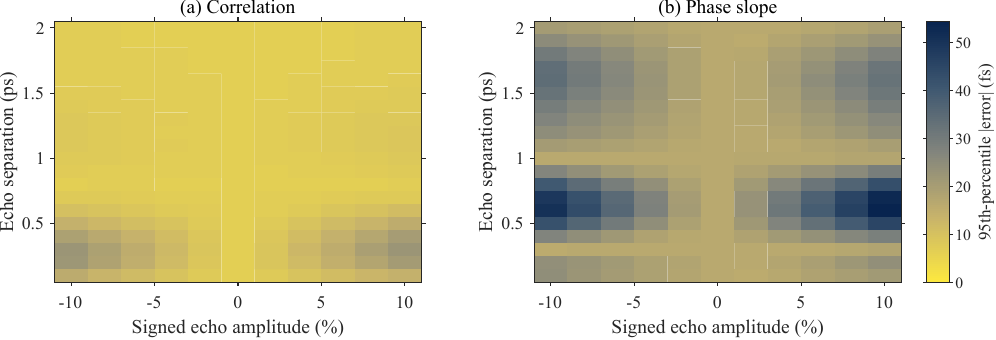}
		\caption{Signed-echo sensitivity of (a) cross-correlation and (b) phase slope. Both panels use an identical color scale for direct comparison. Each cell pools 320 trials at combined $s=0.02$. Echo amplitude and separation vary independently.}
		\label{fig:echo}
	\end{figure*}

	\subsection{Illustrative thickness model}
	We compare direct transmission through a simulated slab with transmission including internal reflections.
	
	For a normally illuminated, lossless nondispersive slab of known index $n=1.52$ in air ($n_{\mathrm{air}}=1$), the direct propagation delay $\tau_d$ and inferred thickness $\hat d$ from an estimated delay $\hat\tau$ are
	\begin{equation}\label{eq:thickness}
		\tau_d=\frac{(n-1)d}{c_0},\qquad
		\hat d=\frac{c_0\hat\tau}{n-1},
	\end{equation}
	where $d$ is the true thickness and $c_0$ is the vacuum speed of light.
	
	The index is inspired by the LDPE-film example in \cite{kolpatzeck2021}, rather than measured on a new sample. Thicknesses of 10, 17, 25, 50, 75, 100, 150, 250, 500, and 1000 $\mu$m give direct delays of approximately 17--1735 fs. With air on both sides of the slab, the direct-pass transfer function is
	\begin{equation}\label{eq:directtransfer}
		H_0(f)=\frac{4n}{(n+1)^2}e^{-j2\pi f\tau_d},
	\end{equation}
	where $4n/(n+1)^2$ accounts for normal-incidence transmission across both air--slab interfaces and internal reflections are excluded.
	
	The full-slab transfer function includes those additional contributions:
	\begin{equation}\label{eq:slabtransfer}
		H_{\rm slab}(f)=\frac{H_0(f)}{1-\rho^2e^{-j4\pi fnd/c_0}},\quad
		\rho=\frac{n-1}{n+1}.
	\end{equation}
	Here, $H_{\rm slab}(f)$ is the total transmission relative to the reference, and $\rho$ is the normal-incidence field reflection coefficient from slab to air. The denominator sums internal round trips, spaced by $2nd/c_0$, with a relative field factor of $\rho^2$ per round trip. Unlike the independent echo sweep, these quantities are fixed by $n$ and $d$. Frequency is in THz, time in ps, and length in $\mu$m.
	
	Both variants use combined stress $s=0.02$, the same fixed gate, and direct delay $\tau_d$ as the target. The conversion assumes known $n$ and excludes absorption, dispersion, and scattering.

	\begin{figure*}[!t]
		\centering\includegraphics[width=\figurescale\textwidth]{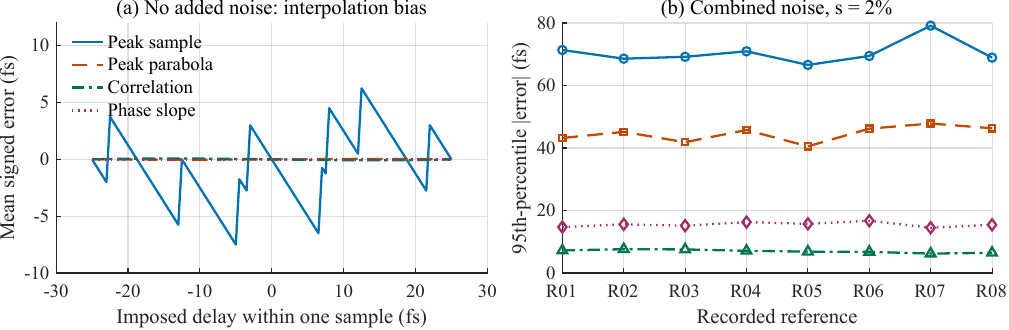}
		\caption{(a) Mean signed error across eight templates during a no-added-noise sweep over one 50 fs sample interval. The near-zero fitted-estimator curves overlap at this scale. (b) Reference-specific $Q_{95}$ under combined stress $s=0.02$, using 200 trials per reference.}
		\label{fig:bias}
	\end{figure*}

	\begin{figure*}[!t]
		\centering\includegraphics[width=\figurescale\textwidth]{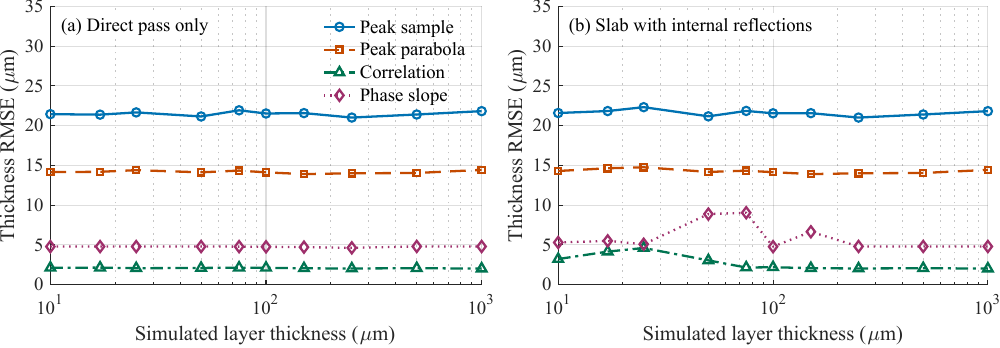}
		\caption{Thickness RMSE for a simulated lossless slab with $n=1.52$: (a) direct pass only and (b) internal reflections retained before the fixed analysis gate is applied. Each point uses 1600 trials with combined stress $s=0.02$. The reference and transmitted waveforms both receive independent added noise.}
		\label{fig:slab}
	\end{figure*}

	\section{Results and Discussion}
	\subsection{Component-wise and combined noise sensitivity}
	Figure~\ref{fig:noise} separates the three perturbation mechanisms. Sample-peak timing exhibits a substantial error floor and the largest tail errors as noise increases. Parabolic fitting reduces discretization error but still depends on a few local samples. Cross-correlation uses the pulse over the analysis gate and has the lowest $Q_{95}$ at the tested nonzero stress levels. Multiplicative and jitter-only cases differ from additive noise, confirming that one background-noise curve does not describe every perturbation scenario.

	Table~\ref{tab:comparison} compares RMSE and $Q_{95}$ at combined stress $s=0.02$. Cross-correlation gives the lowest values for both measures.
	
	\begin{table}[!t]
		\caption{Combined-noise delay errors at $s=0.02$.}
		\label{tab:comparison}\centering
		\begin{tabular}{lrr}\hline
			Estimator & RMSE (fs) & $Q_{95}(|e|)$ (fs)\\\hline
			Sample peak & \RPeak & \PPeak\\
			Parabolic peak & \RParabola & \PParabola\\
			Cross-correlation & \RCorr & \PCorr\\
			Phase slope & \RPhase & \PPhase\\\hline
		\end{tabular}
	\end{table}

	\subsection{Echo overlap, interpolation bias, and reference variation}
	In Fig.~\ref{fig:echo}, error depends on echo overlap. Peak $Q_{95}$ values for correlation and phase slope are \EchoCorr{} and \EchoPhase{}~fs at different grid points. For a weak replica ($|a|\ll 1$) in~\eqref{eq:signal}, ignoring gate truncation and added noise,
	\begin{equation}\label{eq:echophase}
		\begin{aligned}
			\phi(f)&=-2\pi f\tau+\arg\!\left(1+ae^{-j2\pi f\delta}\right)\\
			&\approx -2\pi f\tau-a\sin(2\pi f\delta),
		\end{aligned}
	\end{equation}
	to first order in $a$. The apparent slope of this curved phase over 0.35--1.50~THz depends on $\delta$. Cross-correlation shows overlap bias and smaller tested tail errors.
	
	The no-added-noise sweep in Fig.~\ref{fig:bias}(a) isolates interpolation bias. The maximum absolute cross-correlation error across individual templates is \BiasCorr{} fs, and phase-slope fitting is effectively exact at the reported precision. Under combined 2\% stress, cross-correlation $Q_{95}$ ranges from \RefCorrMin{} to \RefCorrMax{} fs across references [Fig.~\ref{fig:bias}(b)].

	\subsection{From delay precision to thickness sensitivity}
	In Fig.~\ref{fig:slab}, \eqref{eq:thickness} maps delay to thickness. A direct-pass correlation RMSE of about \DirectCorr{}~$\mu$m implies relative errors of 21.3\% at 10~$\mu$m and 0.21\% at 1000~$\mu$m. Internal reflections raise the maximum RMSE to \SlabCorr{}~$\mu$m. At $n=1.52$, the first Fabry--P\'erot echo has amplitude $\rho^2\approx4.26\%$ and separation $2nd/c_0$. At 25~$\mu$m (0.25~ps), it falls in the elevated correlation-error region of Fig.~\ref{fig:echo}(a). At 50--75~$\mu$m (0.51--0.76~ps), it lies in the elevated phase-error band in Fig.~\ref{fig:echo}(b). For $d\ge500$~$\mu$m (separations $\ge5.07$~ps), echo peaks are beyond the gate.
	
	Estimator ranking depends on the gate, phase band, noise, index, and templates. Index error adds $\Delta d/d\approx-\Delta n/(n-1)$ at fixed delay. Full-waveform inversion may help with overlapping echoes. Validation requires repeated raw traces, characterized samples, uncertain optical constants, and exact resampling for larger jitter.

	\section{Conclusion}
	Eight recorded THz-TDS reference pulses were used to benchmark four delay estimators under controlled perturbations on both channels. Interpolated cross-correlation produced the lowest tail errors at the tested nonzero noise levels, achieving a 95th-percentile error of \PCorr{}~fs under combined 2\% additive and multiplicative noise and 5~fs pointwise jitter. Phase-slope fitting was nearly unbiased for pure noise-free shifts but more sensitive to overlapping echoes. A constant-index slab model connected delay precision to thickness sensitivity and showed that internal reflections can degrade thickness accuracy despite sub-sample timing precision.

	\section*{Acknowledgment}
	We would like to thank Sharif High Performance Computing (HPC) center for providing the computational resources of this research.
	
	\bibliographystyle{IEEEtran}
	\bibliography{references}
\end{document}